\documentclass[aps,prd,twocolumn,superscriptaddress,nofootinbib,amsmath,amssymb]{revtex4-2}

\usepackage{amsmath,amssymb}
\usepackage[colorlinks=true,linkcolor=blue,citecolor=blue,urlcolor=blue]{hyperref}

\begin{document}

\title{Subradiance and entanglement of uniformly accelerated atoms near a cosmic string}

\author{Nitesh K. Dubey}
\email[Contact author: ]{nitesh.dubey@iiap.res.in}
\affiliation{Indian Institute of Astrophysics, Block 2, Koramangala, Bengaluru 560034, India}
\affiliation{Pondicherry University, R.V. Nagar, Kalapet, Puducherry 605014, India}

\date{\today}

\begin{abstract}
Two atoms that are uniformly accelerated along a straight cosmic string and coupled
to a massless scalar field feel the string through image and diffraction terms in
the vacuum correlations. For an arbitrary deficit angle, we show by a contour
argument that all dissipative coefficients, the cross-correlations included, obey
the Kubo-Martin-Schwinger relation, so the atoms always relax to a product of thermal
states at the Unruh temperature, whatever the deficit angle and the positions of the
atoms. We express the coefficients as a sum over images plus a diffraction integral.
On the string, the local decay rate of an atom is multiplied by $\nu$, where
$2\pi/\nu$ is the angle around the string. For atoms that
start in a Werner state, the coherence that carries the initial entanglement decays
at exactly the sum of the local decay rates, independently of the cross-correlations,
so close to the string this entanglement dies sooner. The entanglement regenerated
after the dark period instead decays at the subradiant rate. When one atom is on the
string, this rate scales with the separation $L$ as $L^{\min(2\nu,4)}$ instead of
$L^2$, because an atom on the axis couples only to the axially symmetric field modes.
For $1<\nu<2$ the exponent therefore measures the deficit angle, and the regenerated
entanglement lives an order of magnitude longer than in Minkowski spacetime. At
distances of order $1/\omega$ from the string, oscillating image terms can reverse
both effects. We also give the stationary state in closed form for arbitrary
coefficients and show that, for realistic strings, all of these effects are of
relative order the string tension times Newton's gravitational constant.
\end{abstract}

\maketitle

\textit{Introduction.}
A uniformly accelerated observer perceives the Minkowski vacuum as a thermal bath at
the Unruh temperature $T=a/2\pi$~\cite{Unruh1976}. For atoms coupled to a common
quantum field, the vacuum fluctuations therefore act as a thermal environment that
can both destroy and create entanglement. This has been studied for accelerated
atoms coupled to scalar~\cite{Benatti2004,HuYu2015, Dubey2026} and
electromagnetic~\cite{Yang2016} fields, and for atoms in de Sitter
spacetime~\cite{HuYu2013}.

Cosmic strings are topological defects that may have formed in symmetry-breaking
phase transitions in the early universe~\cite{Vilenkin1994}. The spacetime around a
straight string is locally flat but has a deficit angle $2\pi(1-1/\nu)=8\pi G\mu$,
where $\mu$ is the string tension. This conical topology changes the vacuum
fluctuations near the string. It modifies, for example, the response of static and
accelerated detectors~\cite{DaviesSahni1988,Cai2015,Zhou2016}, the geometric phase
of an atom~\cite{Cai2018}, the collective emission of two atoms~\cite{CaiRen2018rad},
the entanglement dynamics of static atoms~\cite{He2020}, and entanglement
harvesting~\cite{Ji2024}. Observations bound $G\mu<1.5\times10^{-7}$ for
Nambu-Goto strings~\cite{Planck2014}, so $\nu-1\simeq4G\mu<6\times10^{-7}$. Large
deficit angles, such as $\nu=2$ and $3$, are relevant to analog conical
defects~\cite{He2020}.

The entanglement dynamics of two atoms accelerated along a cosmic string was
studied in Ref.~\cite{Huang2020} for $\nu=2$ and $3$. In this Letter, we treat an
arbitrary deficit angle and identify the mechanisms by which the string acts. We
show that the string has opposite effects on the initial and the regenerated
entanglement. It shortens the life of the initial entanglement, because it raises
the local decay rates, and it lengthens the life of the regenerated entanglement,
because it suppresses the subradiant decay rate. We find that this rate obeys a
scaling law whose exponent is set by the deficit angle. We also give the stationary
state for arbitrary coefficients and estimate the size of these effects for
realistic strings. 

\textit{Model.}
The string lies along the $z$ axis, and the line element in cylindrical
coordinates is $ds^2=dt^2-dr^2-r^2d\theta^2-dz^2$ with $0\le\theta<2\pi/\nu$. Two
identical two-level atoms with level spacing $\omega$ couple to a massless scalar
field through $H_I=\mu[\sigma_2^{(1)}\phi(x_1)+\sigma_2^{(2)}\phi(x_2)]$. They sit
at $\theta=0$ at the radial distances $r_1=r$ and $r_2=r+L$ and are accelerated
along the string,
\begin{equation}
t_\alpha=a^{-1}\sinh a\tau,\qquad z_\alpha=a^{-1}\cosh a\tau .
\label{eq:traj}
\end{equation}
Under the Born-Markov approximation, the reduced density matrix of the atoms obeys
the Kossakowski--Lindblad equation~\cite{GKS1976,Lindblad1976,Breuer2002}. Its
dissipator contains the matrices
$C^{(\alpha\beta)}_{ij}=A_{\alpha\beta}\delta_{ij}-iB_{\alpha\beta}\epsilon_{ij3}
-A_{\alpha\beta}\delta_{3i}\delta_{3j}$, with
\begin{equation}
\begin{aligned}
A_{\alpha\beta}&=\tfrac{\mu^2}{4}\big[\mathcal G^{(\alpha\beta)}(\omega)
+\mathcal G^{(\alpha\beta)}(-\omega)\big],\\
B_{\alpha\beta}&=\tfrac{\mu^2}{4}\big[\mathcal G^{(\alpha\beta)}(\omega)
-\mathcal G^{(\alpha\beta)}(-\omega)\big],
\end{aligned}
\label{eq:AB}
\end{equation}
where $\mathcal G^{(\alpha\beta)}$ is the Fourier transform of the Wightman function
evaluated on the trajectories of atoms $\alpha$ and $\beta$. We write $A_1=A_{11}$,
$A_2=A_{22}$, $A_3=A_{12}=A_{21}$, and similarly for $B$. We keep only the dissipator. The neglected field-induced
Hamiltonian contains the Lamb shifts and an exchange coupling between the atoms.
Because $A_1\neq A_2$, the exchange coupling can change the concurrence
quantitatively, but it commutes with the stationary state found below.

\textit{Coefficients for an arbitrary deficit angle.}
For any $\nu$, the Wightman function of the massless scalar field
is~\cite{Linet1987}
\begin{equation}
\begin{aligned}
G(x,x')&=\frac{\nu\sinh\nu\eta}{8\pi^2rr'\sinh\eta\,
\big(\cosh\nu\eta-\cos\nu\Delta\theta\big)},\\
\cosh\eta&=\frac{r^2+r'^2+\Delta z^2-(\Delta t-i\epsilon)^2}{2rr'} .
\end{aligned}
\label{eq:Gnu}
\end{equation}
On the trajectories~\eqref{eq:traj},
$\cosh\eta_{\alpha\beta}=[r_\alpha^2+r_\beta^2-(4/a^2)\sinh^2(a\Delta\tau/2-i\epsilon)]
/(2r_\alpha r_\beta)$.

The KMS relation~\cite{Kubo1957,Martin1959} follows for every pair of atoms and
every $\nu$. The Wightman function~\eqref{eq:Gnu} is singular only where
$\cosh\eta$ is real and at most $1$. Inside the strip
$-\pi/a<\mathrm{Im}\,\Delta\tau<0$, $\cosh\eta_{\alpha\beta}$ is real only on the
imaginary axis, where it exceeds $1$. On the lower edge of the strip,
$\Delta\tau=x-i\pi/a$, we have $\sinh^2(a\Delta\tau/2)=-\cosh^2(ax/2)$, so
$\cosh\eta_{\alpha\beta}>1$ and $G^{(\alpha\beta)}$ is real and even in $x$. Shifting
the contour to this line gives
\begin{equation}
\mathcal G^{(\alpha\beta)}(\lambda)=e^{\pi\lambda/a}\int_{-\infty}^{\infty}\!dx\,
e^{i\lambda x}\,G^{(\alpha\beta)}\!\left(x-\tfrac{i\pi}{a}\right),
\label{eq:Eucl}
\end{equation}
where the integral is real and even in $\lambda$. Hence
$\mathcal G^{(\alpha\beta)}(-\lambda)=e^{-2\pi\lambda/a}\mathcal G^{(\alpha\beta)}(\lambda)$,
and
\begin{equation}
B_{\alpha\beta}=A_{\alpha\beta}\tanh\frac{\pi\omega}{a}
\label{eq:KMS}
\end{equation}
for all $\alpha$ and $\beta$. The underlying reason is that the boosts in the $t$-$z$
plane, which generate the trajectories~\eqref{eq:traj}, are isometries of the
cosmic string spacetime. For a single detector accelerated along the string, the
thermal response is known~\cite{DaviesSahni1988}; Eq.~\eqref{eq:KMS} extends it to
the cross-correlations, which control the collective dynamics.

To evaluate the coefficients, we use the representation of
Ref.~\cite{BezerraSaharian2009}, which splits Eq.~\eqref{eq:Gnu} into the images of
the source that lie within an angle $\pi$ of it and a diffraction term. Each term has
the Minkowski form, with a real transverse distance $2s$. For such a term, the
Fourier transform on the trajectories~\eqref{eq:traj}
is~\cite{Benatti2004,HuYu2015}
$\lambda f(\lambda,s)/[2\pi(1-e^{-2\pi\lambda/a})]$, with
\begin{equation}
f(\lambda,s)=\frac{\sin[(2\lambda/a)\sinh^{-1}(as)]}{2s\lambda\sqrt{1+a^2s^2}},
\qquad f(\lambda,0)=1 .
\label{eq:f}
\end{equation}
Summing the terms gives
\begin{equation}
\begin{aligned}
\frac{A_{\alpha\beta}}{A_M}={}&\sideset{}{'}\sum_{|k|\le\nu/2}
f\big(\omega,s_k^{(\alpha\beta)}\big)\\
&-\frac{\nu}{\pi}\int_0^\infty\!dy\,
\frac{\sin(\nu\pi)\,f\big(\omega,\sigma_y^{(\alpha\beta)}\big)}
{\cosh\nu y-\cos\nu\pi},
\end{aligned}
\label{eq:coefnu}
\end{equation}
where $A_M=(\Gamma/4)\coth(\pi\omega/a)$ is the Minkowski value,
$\Gamma=\mu^2\omega/2\pi$,
$s_k^{(\alpha\beta)}=\tfrac12[r_\alpha^2+r_\beta^2-2r_\alpha r_\beta\cos(2\pi k/\nu)]^{1/2}$,
and
$\sigma_y^{(\alpha\beta)}=\tfrac12(r_\alpha^2+r_\beta^2+2r_\alpha r_\beta\cosh y)^{1/2}$.
The prime gives weight $1/2$ to terms with $|k|=\nu/2$. For integer $\nu$, the
integral vanishes, and the sum runs over the $\nu$ images. We checked
Eq.~\eqref{eq:coefnu} against a direct numerical evaluation of Eq.~\eqref{eq:Eucl}
for $1\le\nu\le3$; the two agree to a few parts in $10^9$. For an atom on the string,
$\cosh\eta\to\infty$ in Eq.~\eqref{eq:Gnu}, and for every $\nu$
\begin{equation}
A_{\alpha\alpha}\to\nu A_M,\qquad A_{\alpha\beta}\to\nu A_M\,f\big(\omega,\tfrac{r_\beta}{2}\big)
\qquad(r_\alpha\to0).
\label{eq:apex}
\end{equation}

\textit{Dynamics and concurrence.}
Writing $\rho=\tfrac14\sum_{i,j=0}^{3}b_{ij}\,\sigma_i\otimes\sigma_j$ with
$\sigma_0=I$, the dissipator gives, for an initial X state,
\begin{equation}
\begin{aligned}
\dot b_{11}&=-2(A_1+A_2)b_{11}+4A_3b_{33}+2B_3(b_{03}+b_{30}),\\
\dot b_{22}&=-2(A_1+A_2)b_{22}+4A_3b_{33}+2B_3(b_{03}+b_{30}),\\
\dot b_{03}&=-4A_2b_{03}-4B_2-2B_3(b_{11}+b_{22}),\\
\dot b_{30}&=-4A_1b_{30}-4B_1-2B_3(b_{11}+b_{22}),\\
\dot b_{33}&=4A_3(b_{11}+b_{22})-4(A_1+A_2)b_{33}\\
&\quad-4(B_1b_{03}+B_2b_{30}).
\end{aligned}
\label{eq:Bloch}
\end{equation}
The state stays an X state, and its concurrence~\cite{Wootters1998} is
\begin{equation}
\begin{aligned}
E=\max\Big\{0,\;&\tfrac12|b_{11}+b_{22}|-\tfrac12\sqrt{P_+P_-},\\
&\tfrac12|b_{11}-b_{22}|-\tfrac12\sqrt{Q_+Q_-}\Big\},
\end{aligned}
\label{eq:E}
\end{equation}
with $P_\pm=1+b_{33}\pm(b_{03}+b_{30})$ and $Q_\pm=1-b_{33}\pm(b_{03}-b_{30})$. The
coherence between $|01\rangle$ and $|10\rangle$ is compared with the populations of
$|00\rangle$ and $|11\rangle$, and vice versa. We take the Werner state
$p|\phi\rangle\langle\phi|+(1-p)I/4$ with $p=2/3$ and
$|\phi\rangle=(|00\rangle+|11\rangle)/\sqrt2$, for which $E(0)=(3p-1)/2=1/2$, and
use units $\Gamma=\omega=1$.

\textit{Initial entanglement.}
Equation~\eqref{eq:Bloch} gives, exactly,
\begin{equation}
\frac{d}{d\tau}(b_{11}-b_{22})=-2(A_1+A_2)(b_{11}-b_{22}).
\label{eq:decouple}
\end{equation}
The coherence between $|00\rangle$ and $|11\rangle$, which carries the initial
entanglement of the Werner state, therefore decays at the sum of the local rates,
independently of $A_3$ and of all $B$. The second branch of Eq.~\eqref{eq:E} is
$pe^{-2(A_1+A_2)\tau}-\tfrac12\sqrt{Q_+Q_-}$, and close to the string $A_1+A_2$
grows, since $A_1\to\nu A_M$ by Eq.~\eqref{eq:apex}. For $a/\omega=1/2$ and
$\omega L=1/2$, the initial concurrence vanishes at $\Gamma\tau=0.78$, $0.90$,
$1.12$, and $1.40$ for $\omega r\to0$, $1/2$, $1$, and $\infty$ when $\nu=2$, and at
$\Gamma\tau=0.52$, $0.61$, $0.82$, and $1.40$ when $\nu=3$. The dependence on $r$ is
not monotonic, because the image terms oscillate with the distance. At $\omega
r=2$, for instance, the initial entanglement survives until $\Gamma\tau=1.51$ for
$\nu=2$ and $1.50$ for $\nu=3$, longer than far from the string.

\textit{Regenerated entanglement and subradiance.}
After a dark period~\cite{YuEberly2004,Ficek2006}, entanglement is regenerated in
the coherence $b_{11}+b_{22}$. In the limit $\tanh(\pi\omega/a)\to1$, which holds to
$10^{-5}$ for $a/\omega=1/2$, the homogeneous part of Eq.~\eqref{eq:Bloch} has the
decay rates $4(A_1+A_2)$, $2(A_1+A_2)$ (twice), and $4\gamma_\pm$, where
\begin{equation}
\gamma_\pm=\tfrac12\Big[A_1+A_2\pm\sqrt{(A_1-A_2)^2+4A_3^2}\Big]
\label{eq:gamma}
\end{equation}
are the eigenvalues of the matrix $(A_{\alpha\beta})$. The slowest rate, $4\gamma_-$,
belongs to the subradiant mode~\cite{Dicke1954}, and at late times $b_{11}+b_{22}$
decays at this rate. A fit of the concurrence for $40\le\Gamma\tau\le60$ reproduces
$4\gamma_-$ to better than $1\%$.

The string suppresses $\gamma_-$. Since $\gamma_-\simeq\det(A_{\alpha\beta})/(A_1+A_2)$
for nearly collective decay, the relevant quantity is $\det(A_{\alpha\beta})$. In
Minkowski spacetime, $f(\omega,s)=1-\tfrac23(\omega^2+a^2)s^2+O(s^4)$ gives
$4\gamma_-\simeq\tfrac23(\omega^2+a^2)L^2A_M$. With one atom on the string,
Eq.~\eqref{eq:apex} gives $A_1=\nu A_M$ and $A_3=\nu A_M f(\omega,L/2)$, and the
$L^2$ term of $\det(A_{\alpha\beta})$ cancels for every $\nu>1$. We find
\begin{equation}
4\gamma_-\propto L^{\min(2\nu,\,4)}\qquad(r=0,\ \omega L\ll1),
\label{eq:scaling}
\end{equation}
and we confirmed these exponents numerically for $1\le\nu\le3$. In terms of
cylindrical modes, the atom on the axis couples only to the modes with angular
number $m=0$. The noise that the second atom does not share with it comes from the
$|m|\ge1$ modes, whose radial functions vary as $(kL)^{\nu|m|}$, and from the
mismatch of the $m=0$ radial functions, which is of order $(kL)^2$. These two
contributions give $L^{2\nu}$ and $L^4$ in $\det(A_{\alpha\beta})$. For $1<\nu<2$ the
exponent therefore measures the deficit angle, and it joins the Minkowski $L^2$ law
continuously as $\nu\to1$.

For $\omega L=1/2$ and $a/\omega=1/2$, $4\gamma_-/\Gamma=0.0048$ ($\nu=2$) and
$0.0035$ ($\nu=3$) for $\omega r\to0$, against $0.051$ far from the string. At late
times $E\simeq\tfrac12|b_{11}+b_{22}|-\tfrac12\,\mathrm{sech}^2(\pi\omega/a)$, so
the regenerated entanglement disappears a second time when $|b_{11}+b_{22}|$ falls
to $\mathrm{sech}^2(\pi\omega/a)$. This happens at $\Gamma\tau\approx2.0\times10^3$
($\nu=2$) and $2.7\times10^3$ ($\nu=3$) for $\omega r\to0$, against $1.9\times10^2$
far from the string. The string also shortens the dark period, from $1.43/\Gamma$
far from the string to $0.69/\Gamma$ ($\nu=2$) and $0.46/\Gamma$ ($\nu=3$) for
$\omega r\to0$. The suppression is again not monotonic in $r$: for $\nu=2$ and
$\omega r=1$, $4\gamma_-/\Gamma=0.059$.

\textit{Stationary state.}
For arbitrary coefficients, the stationary solution of Eq.~\eqref{eq:Bloch} is
\begin{equation}
\begin{aligned}
b_{11}&=b_{22}=\frac{(A_1+A_2)\big[2A_3B_1B_2-B_3(A_1B_2+A_2B_1)\big]}{D},\\
b_{03}&=-\frac{B_2+B_3b_{11}}{A_2},\qquad b_{30}=-\frac{B_1+B_3b_{11}}{A_1},\\
b_{33}&=\frac{2A_3b_{11}-B_1b_{03}-B_2b_{30}}{A_1+A_2},
\end{aligned}
\label{eq:statgen}
\end{equation}
with $D=A_1A_2[(A_1+A_2)^2-4A_3^2]+(A_1+A_2)^2B_3^2-2A_3B_3(A_1B_1+A_2B_2)$. We
checked Eq.~\eqref{eq:statgen} against the numerical stationary state for $10^4$
random sets of coefficients. It is needed whenever the coefficients do not obey the
KMS relation. Under Eq.~\eqref{eq:KMS}, the numerator of $b_{11}$ vanishes, and
\begin{equation}
\begin{aligned}
&b_{11}=b_{22}=0,\qquad b_{33}=\tanh^2\frac{\pi\omega}{a},\\
&b_{03}=b_{30}=-\tanh\frac{\pi\omega}{a},
\end{aligned}
\label{eq:stat}
\end{equation}
that is, $\rho_\infty=\rho_T\otimes\rho_T$, where $\rho_T$ is the thermal state of
one atom at the Unruh temperature. Because Eq.~\eqref{eq:KMS} holds for every $\nu$
and every pair of positions, this thermalization holds for any deficit angle.

\textit{Realistic strings.}
For $\nu=1+\delta$ with $\delta\ll1$, Eq.~\eqref{eq:coefnu} gives
\begin{equation}
\frac{A_{\alpha\beta}}{A_M}=f\Big(\omega,\frac{|r_\alpha-r_\beta|}{2}\Big)
+\frac{\delta}{2}\int_0^\infty\!dy\,\frac{f\big(\omega,\sigma_y^{(\alpha\beta)}\big)}
{\cosh^2(y/2)}+O(\delta^2).
\label{eq:delta}
\end{equation}
For a single atom, the correction is $\delta A_M K(r)$ with
$K(r)=\int_0^\infty du\,f(\omega,r\sqrt{1+u^2})/(1+u^2)^{3/2}$, so $K(0)=1$, and
$K=0.654$, $0.237$, and $-0.073$ for $\omega r=1/2$, $1$, and $2$ when
$a/\omega=1/2$. For $a/\omega=1/2$ and $\omega L=1/2$, the death time of the initial
entanglement changes by $d(\Gamma\tau_d)/d\nu=-0.92$, $-0.60$, $-0.19$, and $+0.09$
at $\nu=1$ for $\omega r\to0$, $1/2$, $1$, and $2$. With $\delta\simeq4G\mu$ and
$G\mu<1.5\times10^{-7}$~\cite{Planck2014}, the relative change of $\tau_d$ is below
$4\times10^{-7}$ even on the string. The subradiant rate changes by a relative
amount of order $G\mu\ln(1/\omega L)$. The effects described above for $\nu=2$ and
$3$ ($G\mu=1/8$ and $1/6$) are therefore relevant to analog conical defects rather
than to cosmological strings.

\textit{Conclusions.}
We have studied two atoms uniformly accelerated along a straight cosmic string with
an arbitrary deficit angle. Because the boosts that generate the trajectories are
isometries of the conical spacetime, every dissipative coefficient, including the
cross-correlations that drive the collective dynamics, obeys the KMS relation
$B_{\alpha\beta}=A_{\alpha\beta}\tanh(\pi\omega/a)$. The coefficients are a sum over
images plus a diffraction integral, which vanishes for integer $\nu$. For an atom on
the string, the local coefficient is multiplied by $\nu$, and its cross coefficient
with an atom at distance $L$ becomes $\nu A_M f(\omega,L/2)$. As a consequence, the
atoms relax to $\rho_T\otimes\rho_T$, the product of thermal states at the Unruh
temperature, for every deficit angle and every pair of positions. We have also given
the stationary state in closed form for arbitrary coefficients, which applies
whenever the KMS relation fails.

The string acts on the entanglement through two channels, with opposite effects.
The coherence between $|00\rangle$ and $|11\rangle$, which carries the initial
entanglement of a Werner state, decays exactly at the sum of the local rates,
$2(A_1+A_2)$, independently of the cross-correlations. This sum grows near the
string, so the initial entanglement dies sooner: for $a/\omega=1/2$ and
$\omega L=1/2$, it vanishes at $\Gamma\tau=0.78$ ($\nu=2$) and $0.52$ ($\nu=3$) on
the string, against $1.40$ far from it. The regenerated entanglement instead decays
at the subradiant rate $4\gamma_-$, which is controlled by $\det(A_{\alpha\beta})$.
With one atom on the string, the $L^2$ term of this determinant cancels and
$4\gamma_-\propto L^{\min(2\nu,4)}$, because the atom on the axis couples only to the
$m=0$ cylindrical modes. For $1<\nu<2$, the exponent measures the deficit angle, and
it joins the Minkowski $L^2$ law continuously as $\nu\to1$. As a result, the
subradiant rate drops by an order of magnitude, the dark period becomes two to three
times shorter, and the regenerated entanglement survives until
$\Gamma\tau\approx2.0\times10^3$ ($\nu=2$) and $2.7\times10^3$ ($\nu=3$), against
$1.9\times10^2$ far from the string. Both effects depend non-monotonically on the
distance from the string, because the image terms oscillate. At some distances, the
initial entanglement outlives its value far from the string, and the subradiant
rate exceeds it. No single lifetime therefore characterizes the effect of the
string: one has to specify both the stage of the dynamics and the position of the
atoms.

For realistic strings, $\nu-1\simeq4G\mu<6\times10^{-7}$, all of these effects are
of relative order $G\mu$. The death time of the initial entanglement changes by less
than $4\times10^{-7}$ even on the string, and the subradiant rate changes by a
relative amount of order $G\mu\ln(1/\omega L)$. The large effects found for $\nu=2$
and $3$ are therefore relevant to analog conical defects rather than to cosmological
strings. Natural extensions include the electromagnetic field and the field-induced
exchange coupling neglected here, which leaves the stationary state unchanged but
can modify the concurrence at intermediate times. Another is non-uniform motion,
such as finite-time acceleration~\cite{Dubey2026}, for which the KMS relation fails
and the general stationary state applies.



\end{document}